\documentclass{aa}  

\usepackage{graphicx}
\usepackage{txfonts}
\usepackage{orcidlink}
\usepackage{newtxtext,newtxmath}
\usepackage{booktabs}
\usepackage{upgreek}
\usepackage{threeparttable}
\usepackage[T1]{fontenc}
\usepackage{comment,xcolor}
\DeclareRobustCommand{\VAN}[3]{#2}
\let\VANthebibliography\thebibliography
\def\thebibliography{\DeclareRobustCommand{\VAN}[3]{##3}\VANthebibliography}
\usepackage{graphicx}	
\usepackage{amsmath}	
\usepackage{tablefootnote}
\usepackage{url}
\bibpunct{(}{)}{;}{a}{}{,} 
\usepackage{txfonts}
\usepackage{lscape}
\usepackage{rotating}
\usepackage{hyperref}
\hypersetup{colorlinks=true,linkcolor=blue,citecolor=blue,filecolor=blue}

\begin{document}

\title{Discovery of the most distant odd radio circle known to-date reveals its nature as fossil AGN lobes}
\titlerunning{Discovery of the most distant ORC}

   \author{Sam Taziaux \inst{\ref{rub},\ref{rapp}, \ref{csiro_perth}}\orcidlink{0009-0001-6908-2433}  
           \and
           Anna Ivleva \inst{\ref{lmu}} \orcidlink{0009-0004-8086-8922}
            \and
          Patrik M. Veres \inst{\ref{rub}} \orcidlink{0000-0002-9553-2987}
            \and 
          Ildar Khabibullin \inst{\ref{rpc}} \orcidlink{0000-0003-3701-5882}
         \and
           Ray P. Norris \inst{\ref{csiro_sydn},\ref{wsu}}\orcidlink{0000-0002-4597-1906}
           \and
           Elena L. Marci-Boehncke \inst{\ref{rub} }\orcidlink{0009-0005-2161-1403}
            \and
          Lucas Gréaux \inst{\ref{rub}} \orcidlink{0000-0003-0627-8436}
          \and 
          Anna Franckowiak \inst{\ref{rub},\ref{rapp}} \orcidlink{0000-0002-5605-2219}
          \and
          Alec J. M. Thomson \inst{\ref{ska},\ref{csiro_perth}}\orcidlink{0000-0001-9472-041X}
          \and             
          Timothy J. Galvin \inst{\ref{csiro_perth}}\orcidlink{0000-0002-2801-766X}
          \and 
          George H. Heald \inst{\ref{ska},\ref{csiro_perth}}\orcidlink{0000-0002-2155-6054}
          \and
          Björn Adebahr \inst{\ref{rub}}\orcidlink{0000-0002-5447-6878}
          \and
          Christopher J. Riseley\inst{ \ref{rub}, \ref{rapp}}\orcidlink{0000-0002-3369-1085}
          \and
          Ralf-Jürgen Dettmar \inst{\ref{rub}, \ref{rapp}}\orcidlink{0000-0001-8206-5956}
          \and 
          Dominik J. Bomans \inst{\ref{rub}, \ref{rapp}}\orcidlink{0000-0001-5126-5365}
          }
        
         \institute{Ruhr University Bochum, Faculty of Physics and Astronomy, Astronomical Institute (AIRUB), Universitätsstraße 150, 44801 Bochum, Germany \label{rub} \email{sam.taziaux@rub.de}
        \and 
             Ruhr Astroparticle and Plasma Physics Center (RAPP Center), 44780 Bochum, Germany \label{rapp}
        \and 
            Australia Telescope National Facility, CSIRO Space and Astronomy, PO Box 1130, Bentley WA 6102, Australia \label{csiro_perth} 
         \and 
            Universitäts-Sternwarte, Fakultät für Physik, Ludwig-Maximilians-Universität München, Scheinerstr. 1, 81679 München, Germany\label{lmu}
            \and
            Rudolf Peierls Centre for Theoretical Physics, Department of Physics, University of Oxford, Clarendon Laboratory, Parks Rd,
Oxford, OX1 3PU, United Kingdom \label{rpc}
             \and
            Australia Telescope National Facility, CSIRO Space and Astronomy, PO Box 76, Epping, NSW 1710, Australia \label{csiro_sydn}
        \and 
             Western Sydney University, Locked Bag 1797, Penrith South DC, NSW 2751, Australia  \label{wsu}
        \and 
            SKA Observatory, SKA-Low Science Operations Centre, 26 Dick Perry Avenue,Kensington WA 6151, Australia \label{ska}
            }

\date{Accepted XXX. Received YYY; in original form ZZZ}



 
\abstract
    {Odd radio circles (ORCs) are ring-like radio sources, first discovered in ASKAP and MeerKAT surveys, that show no emission at any other wavelength than radio. Despite several proposed formation scenarios, their physical origin is still unclear, and the small number of known examples may give a skewed picture of the underlying population.}
   {A newly detected ORC, ORC\,J0400--4322, notable for both its angular small size and its high redshift, probes these circumstances directly and allows us to test which of the proposed formation models, such as AGN activity, galactic outflows, or merger shocks, best matches an object at the faint, compact end of the distribution.}
   {We present a radio spectropolarimetry analysis of ORC\,J0400--4322, using deep MeerKAT L-band data, complemented by an analysis of optical and mid-infrared light curves of the host galaxy and by cosmological zoom-in simulations of merger-driven shocks.}
   {The host galaxy, a red elliptical galaxy at $z_{\rm phot}=0.838\pm0.027$, is the most distant ORC host known. With a physical diameter of $\sim230$\,kpc, it is  smaller than most ORCs, despite an unusually high radio power for its size. The spectrum is steep ($\alpha=-1.06\pm0.03$), and the equipartition magnetic field of a $1.98\,\upmu$G sits below the CMB-equivalent field strength at this redshift, so inverse Compton losses outpace synchrotron cooling. No conclusive polarised emission is detected across the ring.}
   {An AGN-driven origin, either via precessing jet lobes/spines or proton-dominated end-on jets, provides the most consistent explanation for ORC\,J0400--4322, supported by the detected mid-infrared variability of the host galaxy. Explosive-outflow and merger-shock scenarios, although considered, fail to reproduce the weak polarisation. The lack of polarisation, in contrast to larger, more strongly polarised ORCs, suggests that the ORC class may comprise a `mixed bag of objects' rather than a single unified phenomenon.}


   \maketitle
   
%

\section{Introduction}
Odd radio circles (ORCs) are a recently identified class of extragalactic radio sources distinguished by their nearly circular or ring-like morphology observed at radio wavelengths \citep[e.g.][]{Norris_2021, Koribalski_2021, Gupta_2022, Norris_2025, Gupta_2025, Taziaux_2025_orc, deGasperin_2026}. Typical ORCs have angular diameters of roughly one arcminute, corresponding to physical scales of several hundred kiloparsecs. In some cases, a second, fainter ring structure has also been reported surrounding the main emission feature \citep[e.g.][]{Norris_2022, Riseley_2024, Taziaux_2025_orc, deGasperin_2026}.

The first examples of ORCs were discovered during the pilot observations of the Evolutionary Map of the Universe survey \citep[EMU;][]{norrris_2011,Hopkins_2025} using the Australian Square Kilometre Array Pathfinder \citep[ASKAP;][]{Hotan_2021}. These early discoveries were made in the EMU pilot survey \citep[EMU-PS1;][]{Norris_2021b}. The initial sample described by \citet{Norris_2021a} included several objects: ORC\,1 (ORC\,J2103–6200), centred on an elliptical galaxy; ORCs\,2/3 (ORC\,J2058–5736), associated with a double-lobed active galactic nucleus (AGN) but later excluded from the class of bona fide ORCs; and ORC\,4 (ORC\,J1555+2726), which was first detected in GMRT observations and later also visible in deep MeerKAT imaging \citep[][]{Norris_2021,Riseley_2024,Coil_2024}. Subsequently, ORC\,5 (ORC\,J0102–2450) was identified in ASKAP data \citep[][]{Koribalski_2021}. A much smaller example, ORC\,J0219–0505, with a physical diameter of about 114\,kpc, has been detected in the MIGHTEE survey conducted with MeerKAT \citep[][]{Norris_2025}. 
Besides ASKAP and MeerKAT, LOFAR also has the sensitivity and angular resolution required to detect and resolve these structures \citep[e.g.][]{deGasperin_2026}.
Additional ORCs have since been reported in the literature, including ORC\,J2223–4834 \citep[][]{Gupta_2022}, ORC\,J0356--4216 \citep{Taziaux_2025_orc} and several new candidates such as ORC\,J0210–5710, ORC\,J0402–5321, ORC\,J0452–6231, ORC\,J1313–4709, and ORC\,J2304–7129 \citep[][]{Gupta_2025}. The host galaxies associated with these systems typically appear to be massive ($\gtrsim10^{11}\,{\rm M_\odot}$) and relatively old stellar populations with ages exceeding about 1\,Gyr \citep[][]{Rupke_2024, Coil_2024}.

As more candidates were identified, the definition of ORCs has gradually become more restrictive in order to distinguish them from other forms of circular radio emission. A commonly adopted description characterises ORCs as edge-brightened circular structures seen in radio continuum images, generally lacking clear counterparts at other wavelengths, centred on a distant galaxy, and having physical sizes comparable to the virial radius of the central galaxy or its dark matter halo \citep[][]{Koribalski_2024b,Norris_2025}. In parallel, several other circular radio structures have been reported that share some morphological similarities with ORCs but may arise from different physical mechanisms \citep[e.g.][]{Filipovic_2022,Bordiu_2024, Lochner_2023, Koribalski_2024a, Koribalski_2024b, Dolag_2023, Gupta_2022, Filipovic_2026, deGasperin_2026}. These systems span a wide range of physical sizes, environments, and morphologies. One example is the so-called Physalis system (ASKAP\,J1914–5433), which exhibits large radio shells surrounding an interacting pair of galaxies, suggesting that such structures can form in dynamically disturbed environments \citep[][]{Koribalski_2024b}. At much smaller physical scales, objects within our own Galaxy have been identified that resemble ORCs morphologically but differ significantly in size and likely origin. An example is the recently reported structure known as Kýklos near the Galactic centre, which has a diameter of only a few kiloparsecs and exhibits a comparatively flat spectral index ($\alpha = -0.12 \pm 0.56$). This spectral behaviour may indicate a substantial thermal component, potentially consistent with thermal bremsstrahlung emission \citep[][]{Bordiu_2024}. The structure has been interpreted as a possible evolved supernova remnant expanding into an extremely low-density environment \citep[][]{Bordiu_2024, Sarbadhicary_2023}. 
A striking observational property of ORCs is the lack of diffuse emission counterparts at other wavelengths, including optical, infrared, or X-ray bands \citep[e.g.][]{Norris_2022, Koribalski_2024b}. Despite this, most confirmed ORCs appear to be spatially associated with massive elliptical galaxies located near their centres \citep[e.g.][]{Koribalski_2021, Norris_2021, Norris_2021a, Rupke_2024, Fujita_2024, Lin_2024, Shabala_2024, Yamasaki_2024, Coil_2024, Taziaux_2025_orc}. The similarities among the host galaxies suggest that the formation of ORCs may be linked to the evolutionary history or energetic activity of these systems.
The radio emission from ORCs is typically faint and extended, with integrated flux densities of approximately $1 - 5$\,mJy at frequencies around 1\,GHz. Measurements of the radio spectral index generally indicate steep negative values ($\alpha < -0.4$, where $S \propto \nu^\alpha$), implying that the emission is predominantly non-thermal in origin and likely produced by synchrotron radiation from relativistic electrons \citep[e.g.][]{Norris_2022}. Polarisation observations further support this interpretation, with the two ORCs for which polarimetric observations are currently available showing evidence for ordered magnetic fields within the shell-like structures \citep[][]{Norris_2022, Taziaux_2025_orc}.

Despite increasing observational constraints, the physical origin of ORCs remains uncertain and is actively debated. A number of theoretical scenarios have been proposed. One possibility is that ORCs represent large-scale shock waves generated by energetic transient events in galaxies, such as mergers of supermassive black holes \citep[e.g.][]{Yamasaki_2024, Norris_2021}, galaxy mergers \citep[e.g.][]{Dolag_2023, Koribalski_2024b, Yamasaki_2024, Ivleva_2026}, or intense episodes of star formation that drive starburst-powered shocks \citep[e.g.][]{Norris_2021, Coil_2024}. In these models, shocks propagating through the circumgalactic (CGM) or intergalactic medium accelerate relativistic particles, producing the observed synchrotron emission.
Alternative explanations include remnants of large-scale galactic outflows, described as outflowing galactic radio-emitting structures (OGREs), where energetic mass ejection events generate expanding shells of synchrotron-emitting plasma \citep[][]{Fujita_2024}. Other studies have proposed that ORCs may be related to galaxies surrounded by diffuse large-scale radio emission, sometimes referred to as galaxies with large-scale ambient radio emission (GLAREs), which could represent either an evolutionary precursor or a related phenomenon \citep[e.g.][]{Gupta_2022, Gupta_2025}. Additional hypotheses involve the re-energisation of relic radio lobes from past AGN activity by shocks associated with galaxy group or cluster mergers \citep[][]{Shabala_2024}, synchrotron emission produced in cosmological virial shocks surrounding galaxy halos \citep[][]{Yamasaki_2024}, or the long-term evolution of bubbles inflated by AGN jets that subsequently expand and mix with the surrounding medium \citep[][]{Lin_2024}.

In this work, we report the discovery of a much more distant ORC with a smaller angular extent, ORC\,J0400--4322, based on MeerKAT L-band observations. This paper is structured as follows. In Sect.~\ref{data}, we describe the data processing. The properties of the ORC itself, as well as its radio continuum properties and polarisation properties are described in Sect.~\ref{sec:properties}. Then, we discuss the observational bias in the current ORC sample in Sect.~\ref{bias}, and we constraint the nature of ORCs in Sect.~\ref{sec:nature}. In Sect.~\ref{conclusion}, we present a summary of our work and our conclusions.

\section{Observation and data reduction}
\label{data}
\subsection{Observation}
ORC\,J0400--4322 was observed with the MeerKAT radio telescope (project ID: SCI-20190418-EE-01, PI: E. Elson) in L-band (1.28\,GHz) on 18 and 24 May 2019. These observations were part of a radio study focused on the galaxy pair NGC\,1512/1510.
Although the source was not the main target, it is located at an angular distance of $36\arcmin$ from the phase centre of the field. This position is still within the primary beam of MeerKAT at L-band \citep{Sekhar_2022}. The rms noise at the position of ORC\,J0400--4322 is $12\,\upmu\mathrm{Jy\,beam^{-1}}$, compared to $3\,\upmu\mathrm{Jy\,beam^{-1}}$ near the phase centre.

\begin{figure*}
    \centering
    \includegraphics[width=\linewidth]{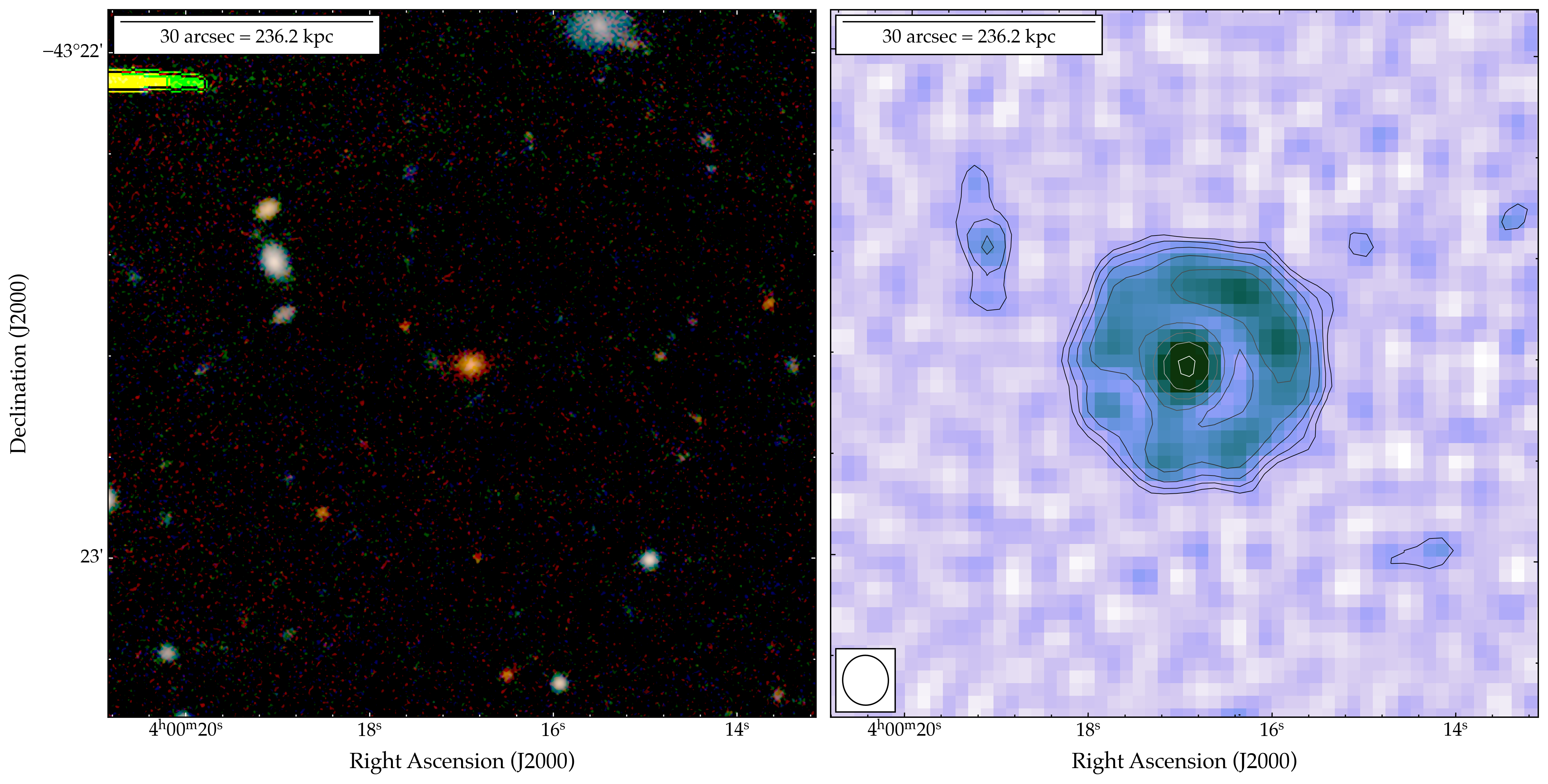}
    \caption{Colour-composite image of the Legacy-Survey (left) and the 1.28\,GHz total intensity image (right) of ORC\,J0400--4322. The contours start at $3\,\sigma$ and increase by a factor of $\sqrt 2$ ($\sigma = 12\,\upmu$Jy/beam). The scale in the top left corner is calculated through the distance to the host galaxy. The beam of $5.9\arcsec \times 5.4\arcsec$ is shown in the lower left corner.}
    \label{fig_desi_meerkat}
\end{figure*}

\subsection{Data reduction}
The MeerKAT L-band observations cover the frequency range from 856 to 1712\,MHz with 4096 frequency channels, corresponding to a central frequency of 1284\,MHz. The data were calibrated using the \texttt{CARACal} pipeline \citep{Jozsa_2020} following the standard MeerKAT calibration strategy.
Radio frequency interference (RFI) was identified and flagged using \textsc{Tricolour} \citep{Hugo_2022}, employing the standard MeerKAT calibrator first-pass strategy. The primary calibrator J0408--6545 was used to determine the absolute flux density scale and the bandpass response, while the complex gain solutions were derived from the phase calibrator J0440--4333. Cross-calibration was performed on baselines longer than 150\,m using the MeerKAT sky model of J0408--6545. Instrumental polarisation leakage was calibrated using the primary calibrator, which is only weakly linearly polarised \citep[$\lesssim0.1\,\%$;][]{Taylor_2024}.
No suitable polarisation angle calibrator was observed during the observations. Consequently, an absolute calibration of the electric vector position angle could not be performed. While this does not affect the determination of the polarised intensity or the rotation measure, the absolute orientation of the intrinsic magnetic field orientations remains uncertain.

Iterative imaging and self-calibration were performed using WSClean \citep{wsclean} and CASA \citep{casa}. Phase-only, frequency-independent self-calibration was applied with solution intervals ranging from 2.5\,min down to 10\,s. The imaging was iterated until convergence was reached, using Briggs weighting with robust values of $-1$, $-0.5$, $-0.3$, $0$, and $0.3$ to gradually recover the diffuse emission.
Self-calibration was carried out independently for the two observing days. In addition, the 856\,MHz bandwidth was split into 32 sub-bands of 26.75\,MHz each to minimise bandwidth smearing below the synthesised beam during wide-field imaging.
Multi-frequency and multi-scale CLEAN \citep{hoegbom_1974} was applied, together with interactive masking using \texttt{flint\_masking}\footnote{\url{https://github.com/flint-crew/flint}} (Galvin et al., in prep.) around detected sources in order to reduce artefacts and flux scattering while preserving real emission.
After obtaining stable calibration solutions on the target field, the final Stokes $I$ imaging was produced using Briggs weighting with \texttt{robust} $= -1$, resulting in a resolution of $5.9\arcsec \times 5.4\arcsec$ and an rms noise level of 12\,$\upmu$Jy\,beam$^{-1}$. We add \texttt{-no-mf-weighting} in the last round of imaging to ensure not to include artificial spectral substructures. Primary beam correction was applied using the \texttt{-apply-primary-beam} option in WSClean. Polarisation imaging and rotation measure synthesis process are detailed in Appendix~\ref{app:polarisation_data}

\begin{figure*}
    \centering
    \includegraphics[width=\linewidth]{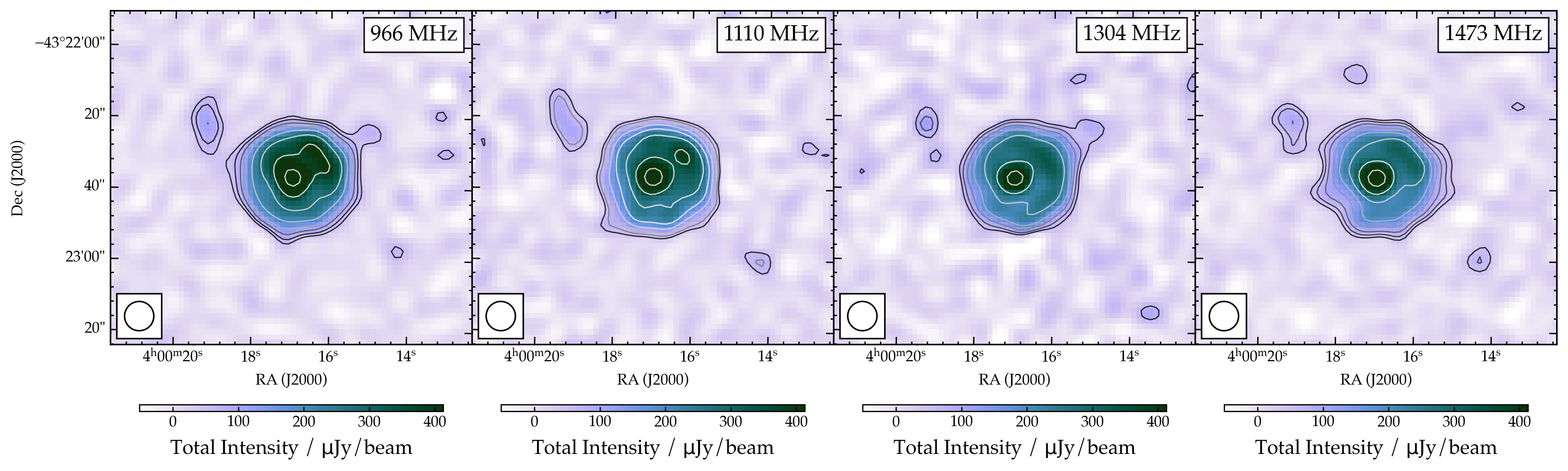}
    \caption{Total intensity maps of the MeerKAT sub-bands at 966, 1110, 1284, and 1535\,MHz of the ORC\,J0400--4322. Contours start at $3\sigma$ and increase by factors of $\sqrt{2}$. From left to right, the noise levels are $\sigma = [9.5, 7.5, 9.3, 3.6]\,\upmu$Jy/beam. The circular beam of $8.2\arcsec$ is shown in the lower left corner.}
    \label{fig:subbands}
\end{figure*}

\section{Properties of ORC\,J0400--4322}
\label{sec:properties}
We propose that the newly identified extragalactic radio source shown in Fig.~\ref{fig_desi_meerkat}, located at RA$=04^{\rm h}00^{\rm m}16.8977^{\rm s}$ and Dec$=-43^{\rm d}22^{\rm m}37.160^{\rm s}$ (Galactic latitude $b=-48.82^\circ$), represents a new ORC, which we designate as ORC\,J0400--4322. 
This classification is motivated by the source satisfying all defining observational characteristics of an ORC. 
In particular, it is detected exclusively at radio wavelengths and exhibits the characteristic edge-brightened circular morphology, as shown in the right panel of Fig.~\ref{fig_desi_meerkat}. An overlaid visualisation of ORC\,J0400--4322 is shown in Fig.~\ref{fig:optical_radio} in Appendix~\ref{app:optical_radio}. Assuming the distance of the central host galaxy, we derive a physical diameter of approximately 230\,kpc. This is substantially smaller than the characteristic sizes of most previously identified ORCs, including ORC\,1 \citep{Norris_2021a}, ORC\,4 \citep{Norris_2021}, ORC\,5 \citep{Koribalski_2021}, and ORC\,J0102--2450 \citep{Taziaux_2025_orc}, all of which have diameters of roughly 400 to 600\,kpc, but is larger than ORC\,J0219--0505 \citep{Norris_2025} with a size of 114\,kpc. 
Fig.~\ref{fig_desi_meerkat} also reveals a galaxy located near the geometric centre of the radio ring, which we identify as the likely host galaxy. Its properties are discussed in the following section. Taken together, the radio-only detection, the edge-brightened circular morphology, and the presence of a central host galaxy strongly support the classification of this source as an ORC.

\subsection{Basic properties of the host galaxy}
\label{sec:host}
The host galaxy, WISEA\,J040016.89--432237.1, is classified as a red luminous galaxy \citep{Zhou_2023}. The photometric redshift from DESI survey of the host is $z_{\rm phot}=0.838\pm0.027$ \citep{Zhou_2021}, making it the most distant ORC host identified to date \footnote{We acknowledge that this is a photometric redshift and that it is subject to systematic uncertainties beyond the quoted fit error. No spectroscopic redshift is currently available. For the analysis in this work, we therefore adopt $z_{\rm phot}=0.838\pm0.027$.}.
Its optical morphology, shown in Fig.~\ref{fig_desi_meerkat}, is consistent with that of a massive elliptical galaxy.
The WISE colours \citep{Wright_2019} of the host galaxy are $W1-W2 = 0.132\pm0.078$ and $W2-W3 = 2.206$, without applying a $K$-correction.
We note that the $W3$ magnitude from the AllWISE catalogue \citep{Wright_2019} represents only an upper limit. Nevertheless, the host occupies the same region of WISE colour space as the hosts of ORC\,1, ORC\,4, ORC\,5, and ORC\,J0102--2450 \citep{Norris_2021a, Norris_2021, Koribalski_2021, Taziaux_2025_orc}. Finally, the optical image shown in Fig.\ref{fig_desi_meerkat} does not reveal any significant overdensity of galaxies within or surrounding the radio ring. This argues against the observed radio emission arising from a superposition of unrelated background sources.

\begin{figure}
    \centering
    \includegraphics[width=\linewidth]{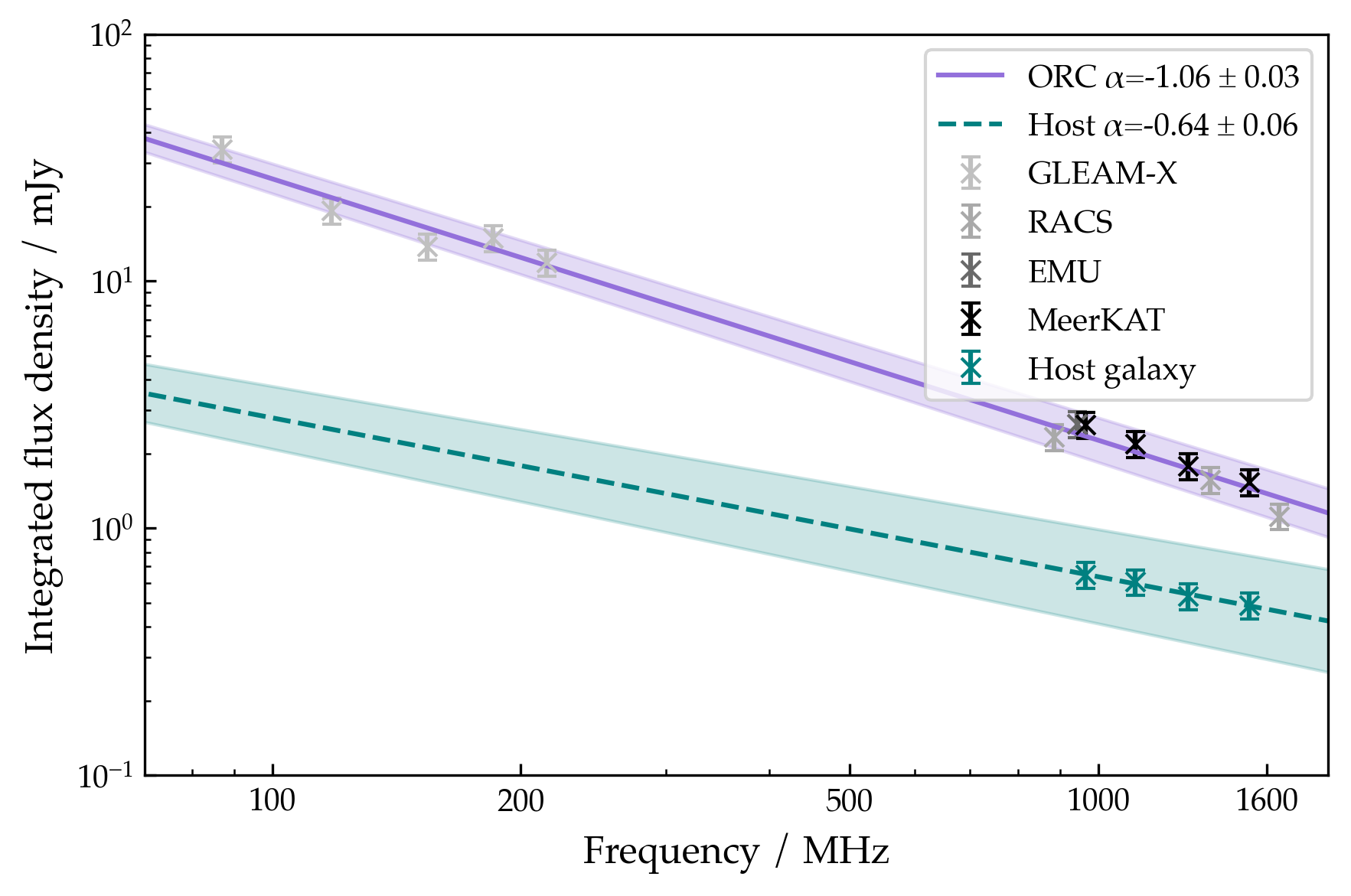 }
    \caption{Spectral energy distribution of ORC\,J0400--4322 (in purple) and only its host galaxy (in cyan). The plot displays the total intensity data with different observations: GLEAM-X \citep{gleamx} ranging between 87 and 215\,MHz, RACS-Low data \citep{racs} at 885\,MHz, ASKAP EMU main survey \citep{Hopkins_2025} at 943\,MHz, RACS-Mid data \citep{racsmid} at 1367\,MHz, RACS-High data \citep{racshigh} at 1655\,MHz  and the MeerKAT sub-band data at 966, 1110, 1284 and 1535\,MHz, presented in this work. For the host galaxy, we only include MeerKAT data. We show a linear fit with $1\,\sigma$ uncertainty using \texttt{lmfit}.}
    \label{fig_sed}
\end{figure}

\begin{figure*}
    \centering
    \includegraphics[width=0.85\linewidth]{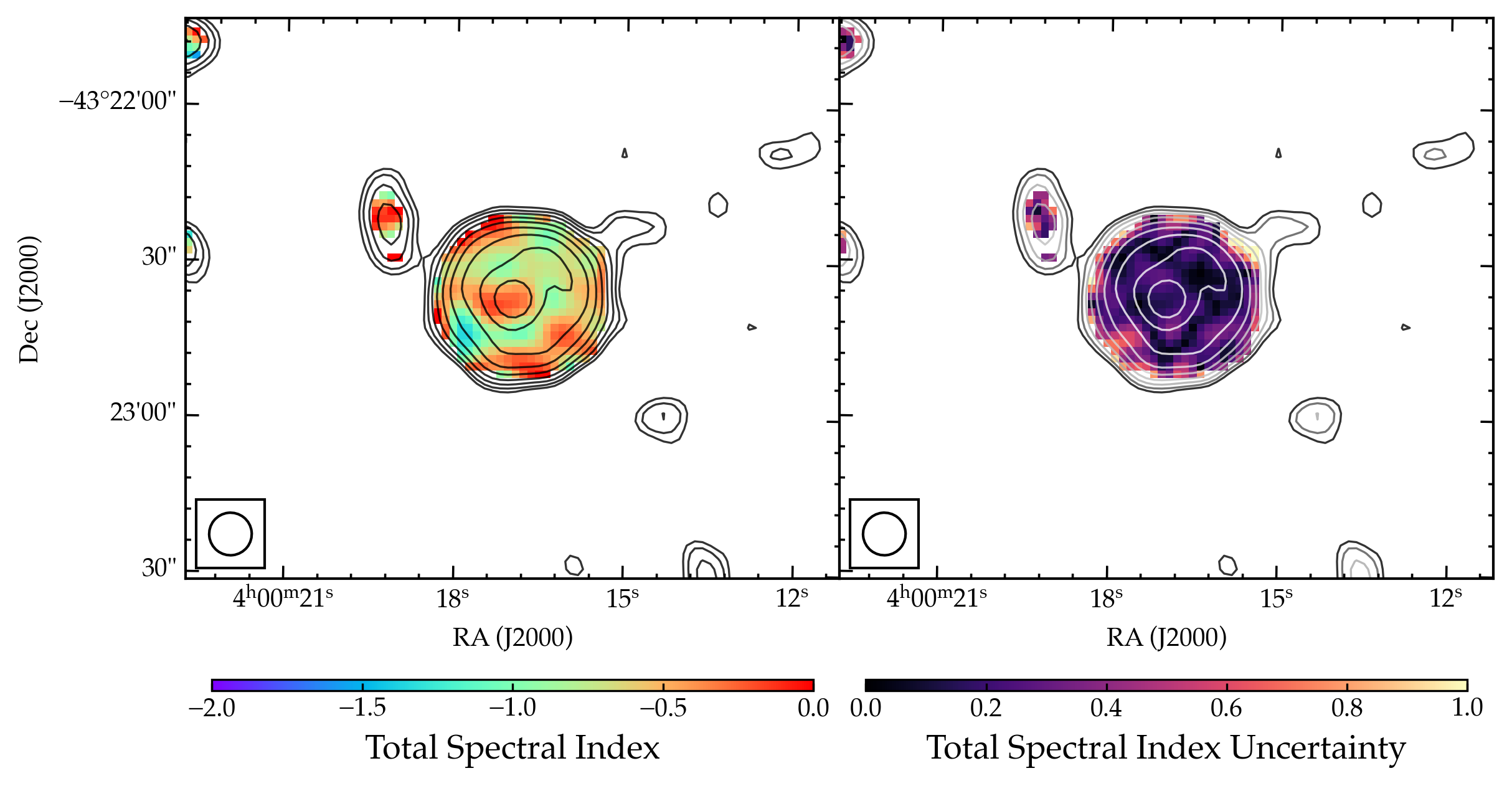}
    \caption{Total inband spectral index (left) and its uncertainty map (right) of ORC\,J0400--4322 with overlaid total intensity at 1.28\,GHz contours starting at $3\sigma$ and increasing by a factor of 2 ($\sigma=9\upmu$Jy/beam). The circular beam of $8.2\arcsec$ is in the lower left corner.}
    \label{fig_spix}
\end{figure*}

\subsection{Radio continuum properties}
\label{sec:RC}
The right panel of Fig.~\ref{fig_desi_meerkat} shows the MeerKAT 1.28\,GHz radio continuum emission and reveals a distinct ring structure. The radio emission extends over $30\arcsec$. The total integrated flux density at 1.28\,GHz of the source is 2.55\,mJy, which is  smaller than the flux density of most other  ORCs \citep[e.g.][]{Norris_2021, Norris_2025, Koribalski_2021, Taziaux_2025_orc}, but larger than that of ORC\,J0219--0505 \citep{Norris_2025}. The inferred radio power, defined as 
\begin{equation}
P_{1.4\,\mathrm{GHz}} = 4\pi D_{\mathrm{L}}^2 S_{1.4\,\mathrm{GHz}} (1+z_{\rm phot})^{-(\alpha+1)},
\end{equation}
resulting in $P_{\rm 1.4GHz}=3.07\times10^{24}\,$W\,Hz$^{-1}$, which is relatively high compared to the currently known ORC population. In the $P_{\rm 1.4GHz}$–size plane, the source is located towards the upper end of the distribution\footnote{The derived radio power and physical size depend on the assumed redshift. For $z=0.6$, we obtain $\log(P_{\rm 1.4\,GHz})=24.57$ and a physical size of 207\,kpc, while for $z=1$, these values increase to $\log(P_{\rm 1.4\,GHz})=25.12$ and 247\,kpc, respectively. In both cases, the source exhibits a relatively high radio power in the context of the relation presented by \citet{Koribalski_2026}.}, suggesting that it has a relatively high radio luminosity for its physical extent \citep{Koribalski_2026}.  The host galaxy has a total flux density of 0.67\,mJy. Furthermore, we observe a brighter region in the north-east part of the ring, which could be related to AGN activity or a shock front (discussed in detail in Sect.~\ref{discussion}).

To analyse the spectral evolution, we split the data into four sub-bands at 966, 1110, 1304, and 1473\,MHz in order to reach nearly the same noise level in each slice. We convolved all images to the same resolution of $8.2\arcsec$ and present them in Fig.~\ref{fig:subbands}. In Fig.~\ref{fig_sed}, we show the integrated flux density values from the MeerKAT sub-bands, together with the GLEAM-X data \citep{gleamx} ranging between 87 and 215\,MHz, 885\,MHz RACS-Low1 data \citep{racs}, 943\,MHz EMU data \citep{Hopkins_2025}, 1367\,MHz RACS-Mid \citep{racsmid} and 1655\,MHz RACS-High data \citep{racshigh}. For each integrated flux density\footnote{At $z_{\rm phot}=0.838$, our data (87--1655\,MHz) span rest-frame frequencies of about 160\,MHz--3.0\,GHz. Flux densities and spectral indices are given throughout the manuscript in the observed frame. For a power law, the observed and rest-frame indices are identical.}, we assume a 10\% uncertainty. For the ORC (ring and host galaxy), we applied a 3$\sigma$ mask at each sub-band and calculated the emission within this region. To isolate the host galaxy emission, we used a beam-sized mask centered on the galaxy and measured the flux within this region. 
The total spectral index of the host galaxy is $-0.67 \pm 0.06$, while that of the full ORC is $-1.06 \pm 0.03$. Both values are in a good agreement to other known ORCs \citep{Norris_2021, Taziaux_2025_orc} and suggests an aged synchrotron electron population, which could be consistent with an AGN-related origin.
For the resolved spectral index and its uncertainty shown in Fig.~\ref{fig_spix}, we use the four MeerKAT sub-bands, presented in Fig.~\ref{fig:subbands}. All images were convolved to a common resolution of $8.2\arcsec$ and clipped at a $3\sigma$ level. We find spectral index values ranging between $-1.7$ and $0$. No clear substructures are observed in the spectral index map.

\subsection{Magnetic field strength}
\label{sec:bfield}
The assumption of energy equipartition between cosmic-ray particles and the magnetic field provides a commonly used method to estimate magnetic field strengths in diffuse radio sources \citep{Beck_2005}. Although this approach is affected by several systematic uncertainties, including the poorly constrained cosmic-ray proton-to-electron ratio, low-energy cutoffs, and source geometry \citep{Pfrommer_2004, Seta_2019, Ruszkowski_2023}, it remains one of the most widely applied techniques for estimating magnetic field strengths. We apply the equipartition assumption using the mean flux at 1.28\,GHz of 0.2\,mJy/beam, adopting a spectral index of $\alpha = -1.06$. We assume a path length corresponding to a scale height\footnote{We assume that the scale height is equal to the radius of the diffuse radio emission of the source.} of 115\,kpc, and we adopt an inclination angle of $0^\circ$, consistent with a face-on configuration expected for a relic AGN-origin scenario (see Sect.~\ref{sec:agn} for a detailed discussion). A proton-to-electron energy ratio of $K=1$ is assumed \citep{Adebahr_2019}.
Under these assumptions, we derive an equipartition magnetic field strength of $B_{\rm eq} = 1.98\,\upmu$G, evaluated at a rest-frame frequency\footnote{Applied to correct the observing frequency for redshift effects in the equipartition calculation.} of 2.35\,GHz. This therefore represents a lower limit, as the path length would be significantly larger if the jet were oriented along our line of sight.

To assess the relative importance of radiative losses, we compare this value to the equivalent magnetic field strength of the cosmic microwave background, $B_{\rm CMB} = 3.25(1+z_{\rm phot})^2 = 10.96\,\upmu$G. Since $B_{\rm eq} < B_{\rm CMB}$, inverse Compton scattering off the CMB photons is expected to dominate over synchrotron losses. This implies that the relativistic electron population in the ORC is more efficiently cooled via inverse Compton processes, which may contribute to the steep observed spectral index and the diffuse, low-surface-brightness nature of the emission.

A detailed description of the polarisation properties, such as the polarised intensity, fractional polarisation, magnetic field orientations and rotation measure, is provided in Appendix~\ref{sec:pol}. As the data have not been XY-phase calibrated, the polarisation angles are arbitrary in an absolute sense.

\begin{figure*}
    \centering
    \includegraphics[width=0.85\linewidth]{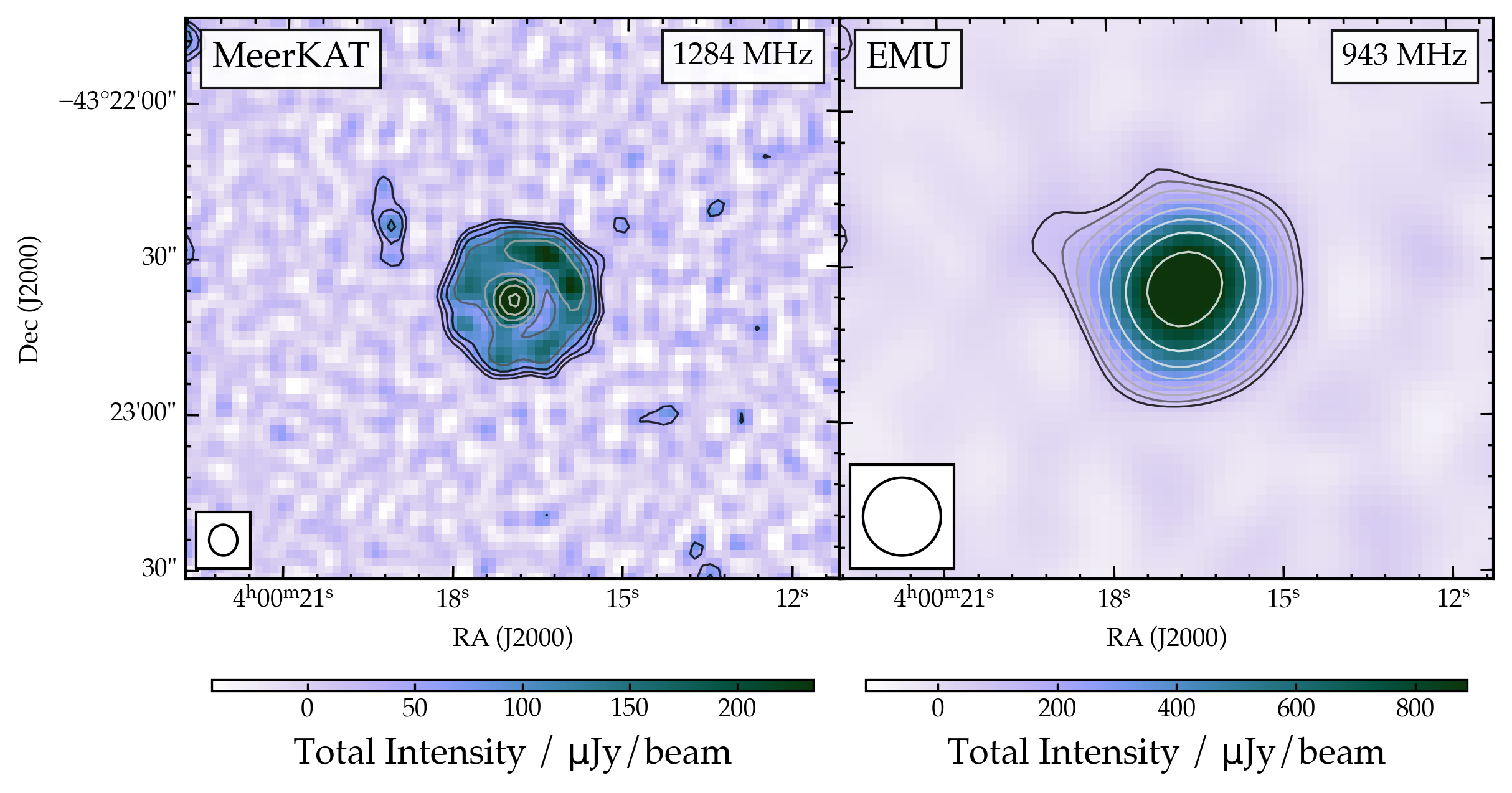}
    \caption{\textit{Left:} Total intensity map at 1.28\,GHz of ORC\,J0400--4322 with a noise level $\sigma$ of $12\,\upmu$Jy/beam observed with MeerKAT. The beam of $5.9\arcsec \times 5.4\arcsec$ is shown in the left corner. \textit{Right:} Total intensity map at 943\,GHz of ORC\,J0400--4322 with a noise level $\sigma$ of $21\,\upmu$Jy/beam observed with EMU \citep{Hopkins_2025}. The circular beam of $15\arcsec$ is shown in the left corner. For both the contours start at $3\sigma$ and increase by factors of $\sqrt{2}$.}
    \label{fig_EMUMKTcomp}
\end{figure*}
\begin{figure}
    \centering
    \includegraphics[width=\linewidth]{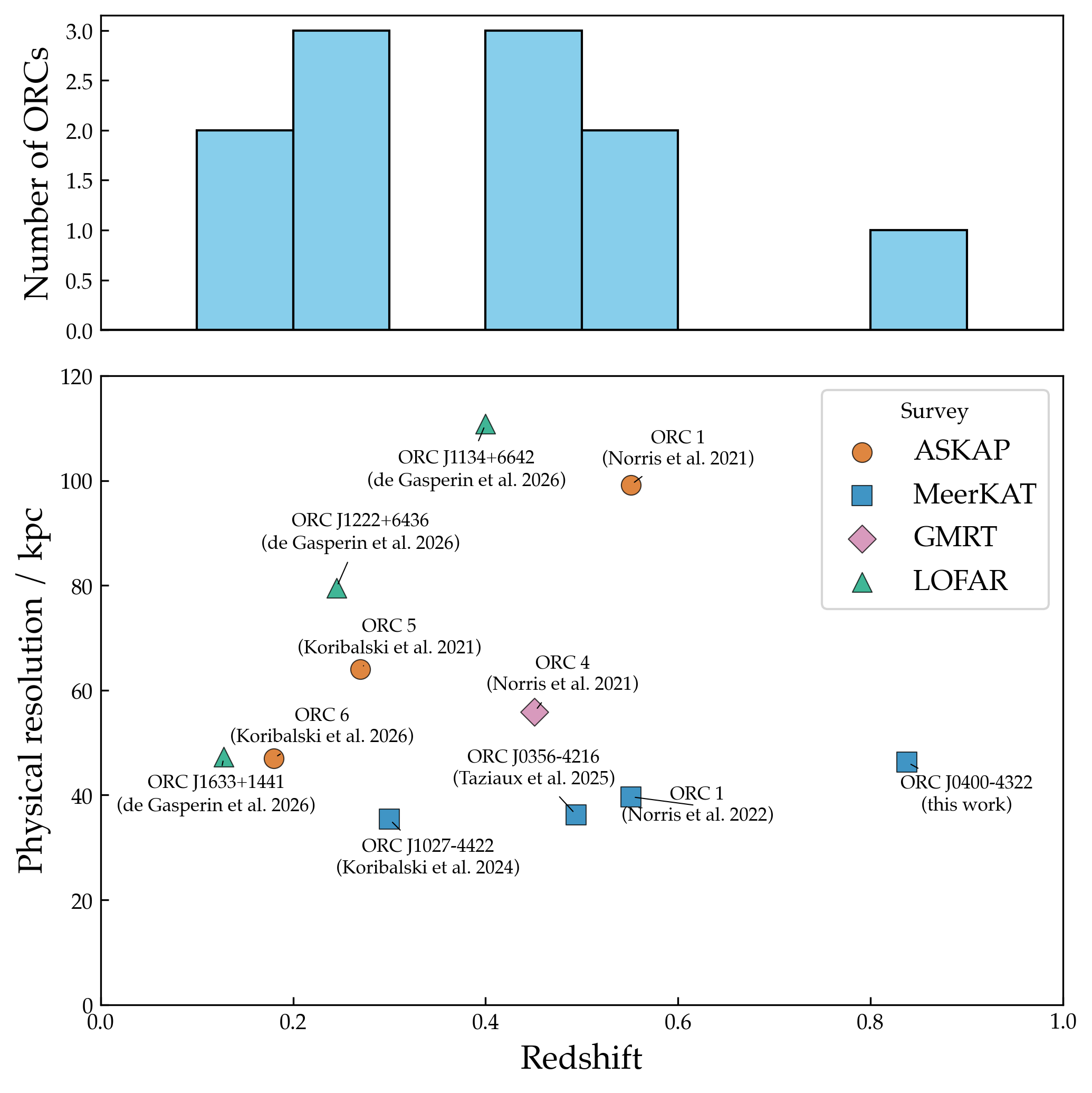}
    \caption{Redshift distribution and physical beam size of the radio observations used to identify and characterise the bona-fide ORC sample. The upper panel shows the redshift distribution of the ORCs. The lower panel displays the redshift as a function of the physical resolution corresponding to the synthesised beam of the radio images, calculated assuming the \texttt{Planck18} cosmology \citep{planckcollabo_2020}. Different symbols and colours indicate the observing survey. ORC\,1 is shown twice because observations from both ASKAP and MeerKAT are included.}
    \label{fig:redshift_distr}
\end{figure}
\section{Discussion}
\label{discussion}
\subsection{Observational biases in the current ORC population}
\label{bias}
Fig.~\ref{fig_EMUMKTcomp} illustrates the importance of both angular resolution and surface-brightness sensitivity for the discovery of ORCs. While the source is detected in the EMU image, its morphology is only marginally resolved and was therefore not classified as an ORC in earlier studies. In contrast, the higher angular resolution and substantially lower noise level of the MeerKAT observations clearly reveal the characteristic edge-brightened ring structure. 
Although the ORC\,J0400--4322 is detected in the $\sim8.2\arcsec$-resolution images shown in Fig.~\ref{fig:subbands}, only the $\sim5.9\times5.2\arcsec$-resolution image resolves the ring clearly enough for an unambiguous identification.

Selection effects due to surface brightness, size and resolution have been discussed in several earlier ORC studies \citep{Norris_2022, Yamasaki_2024, Sarbadhicary_2023, Shabala_2024, Norris_2025, Taziaux_2025_orc}. In particular, the discovery of the faint and small MIGHTEE ORC led \citet{Norris_2025} to suggest that the apparent uniformity of the known ORCs is primarily a selection effect. Here we illustrate this effect for a compact ORC at higher redshift.

The impact of this resolution bias is apparent in the redshift-resolution distribution shown in Fig.~\ref{fig:redshift_distr}. As expected for a fixed angular beam of $\sim15\arcsec$, the ASKAP/EMU observations show an increasing physical resolution scale with redshift, whereas the MeerKAT observations probe substantially smaller physical scales, with resolutions of $\sim35-46$\,kpc over $0.3\lesssim z\lesssim0.84$. Thus, the lack of compact ORCs at high redshift in the ASKAP/EMU sample is consistent with a resolution-driven selection effect rather than an intrinsic absence of such sources. An ORC must span several synthesised beams for its edge-brightened morphology to be recognised. ORC\,J0400--4322 has a physical diameter of $\sim230$\,kpc at $z=0.838$, corresponding to only two EMU beams but approximately five MeerKAT beams. Its detection therefore demonstrates that compact ORCs can exist at higher redshift than suggested by the previously known population, while remaining difficult to identify in lower-resolution wide-area surveys.

Resolution is, however, only one component of this selection effect. The integrated flux density of the ORC\,J0400--4322 is only $0.87$\,mJy, so its diffuse emission is also subject to a strong surface-brightness selection \citep{Norris_2022, Shabala_2024}. Current wide-area surveys are therefore likely to preferentially recover the largest and highest-surface-brightness ORCs. The volumetric number density estimated in \citet{Taziaux_2025_orc} implicitly assumes that most ORCs within the accessible volume are detected; the discovery of the ORC\,J0400--4322 suggests that this assumption may not hold, and the currently known ORC population should be regarded as a lower limit. Quantifying this incompleteness will require dedicated injection-and-recovery simulations and is beyond the scope of this work.

Future surveys with the SKA will combine wide-field survey capability with substantially improved angular resolution and surface-brightness sensitivity, providing a much more complete view of the ORC population. In particular, the ability to resolve lower-luminosity and more compact ORCs at higher redshift will be essential for determining whether the observed size and redshift distributions reflect intrinsic population properties or are primarily shaped by observational selection effects.

\subsection{Constraints on nature of ORCs}
\label{sec:nature}
\subsubsection{Galactic outflow though shock acceleration}
\label{sec:shock}
\begin{figure}
    \centering
    \includegraphics[width=\linewidth]{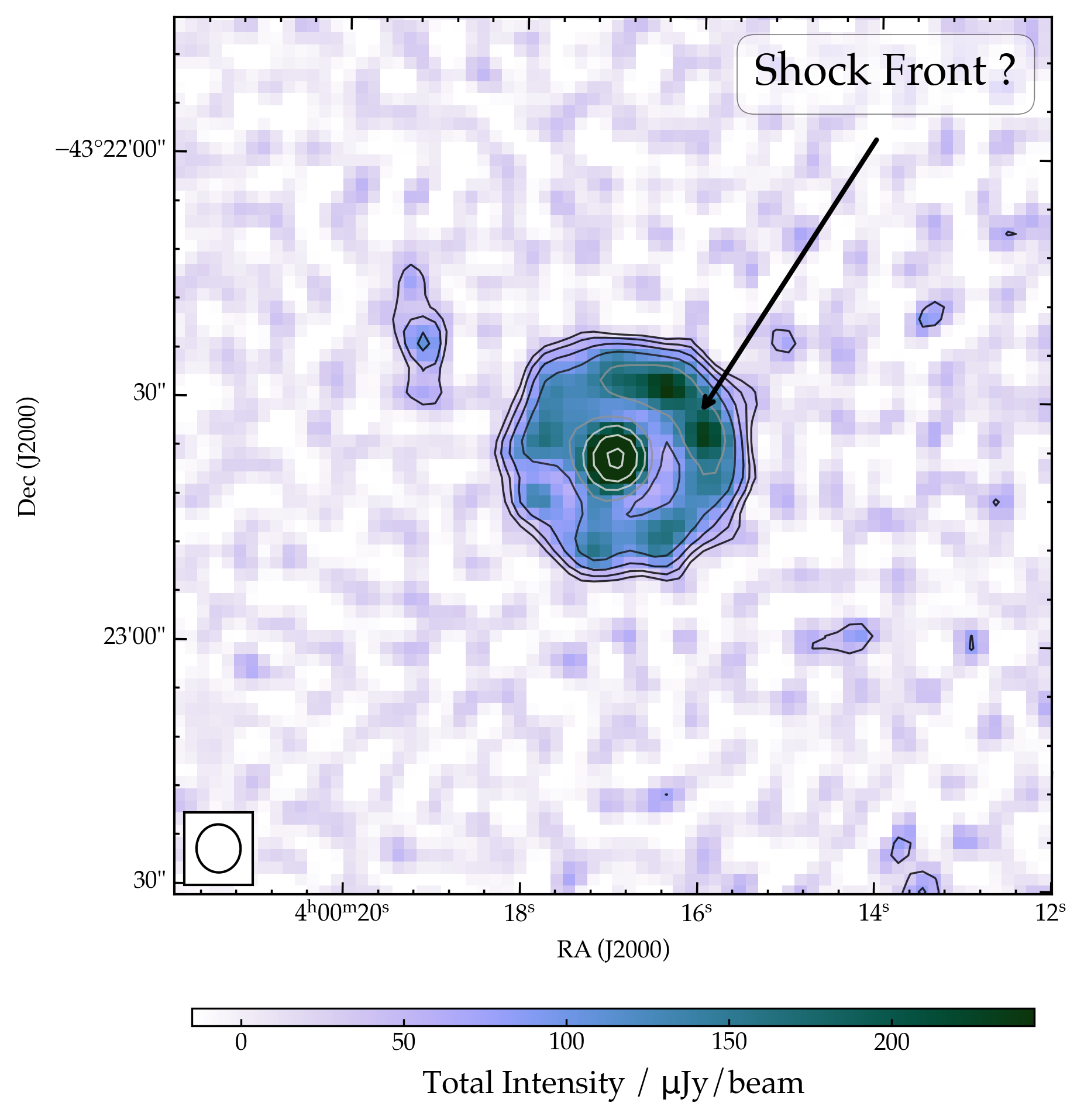}
    \caption{Total intensity map at 1.28\,GHz of ORC\,J0400--4322 with a noise level $\sigma$ of $12\,\upmu$Jy/beam observed with MeerKAT. The overlaid contours of the total intensity start at $3\sigma$ and increase by factor of $\sqrt{2}$. 
    The resolution of $5.9\arcsec \times 5.4\arcsec$ is shown in the lower left corner.}
    \label{fig:shockfront}
\end{figure}
Within the ring of the ORC\,J0400--4322, we identify a region of enhanced radio emission. This enhancement could arise from several physical mechanisms, including the presence of a shock front, as labelled in Fig.~\ref{fig:shockfront}. We also detect an increased level of polarised emission in the same region. Comparing this feature with the sub-band images shown in Fig.~\ref{fig:subbands}, as well as with the lower-resolution image in panel c) of Fig.~\ref{fig_polprop}, suggests that the emission extends further towards the outskirts of the ring. One possible interpretation is that this extended emission is associated with a galactic outflow.

If the ORC\,J0400--4322 is interpreted within the explosive outflow framework of \citet{Fujita_2024}, the observed spectral properties imply a weak shock with a Mach number\footnote{The Mach number is defined as $\mathcal{M}=\sqrt{(2\alpha-3)/(2\alpha+1)}$ \citep{Blandford1987, Fujita_2024}, where $\alpha$ is the spectral index defined by $S\propto\nu^\alpha$.} of $\mathcal{M} \approx 2.14$ based on standard diffusive shock acceleration relations \citep{Blandford1987}. In this regime, inefficient particle acceleration and weak shock compression imply a late evolutionary phase in which synchrotron emission rapidly fades through radiative ageing.
However, this interpretation leads to a fundamental tension. In the inverse Compton–dominated regime expected for the inferred magnetic field strength, the electron cooling time at GHz-emitting energies becomes significantly shorter than the dynamical expansion time of a $\sim100$\,kpc-scale shock. Therefore, the model of \citet{Fujita_2024} predicts rapid fading and loss of morphological contrast, with the emission becoming increasingly diffuse and surface-brightness suppressed. The presence of a well-defined ring structure is difficult to maintain under these conditions, unless continuous or spatially extended re-acceleration is operating, which is not the case. Such re-acceleration would be expected to produce regions of relatively flatter radio spectra and enhanced synchrotron emissivity, where radiative losses are compensated by the ongoing acceleration of relativistic electrons. We do not find evidence for such spatially extended re-acceleration in our spectral and polarisation data.

A second inconsistency arises from the weak-shock regime. For $\mathcal{M}\lesssim2$, diffusive shock acceleration becomes inefficient and produces intrinsically steep electron spectra. Such shocks are generally unable to sustain bright, extended synchrotron shells unless the magnetic field substantially exceeds the equipartition value. The inferred field strength therefore places the source in a regime of low particle acceleration efficiency and low synchrotron emissivity, making the observed shell morphology difficult to reproduce.
The compact size and steep integrated spectrum are difficult to explain together with a simple model where the source evolves in a self-similar way. Compact sources are expected to be young and to exhibit relatively flat spectra, whereas steep spectra develop only after substantial radiative ageing. The observed combination therefore cannot be fully explained by the standard model.
This combination of weak shocks, inverse Compton–dominated cooling, coherent shell morphology, and a steep radio spectrum is not reproduced by a standard spherical explosive outflow model.

\begin{figure}
    \centering
    \includegraphics[width=0.95\linewidth]{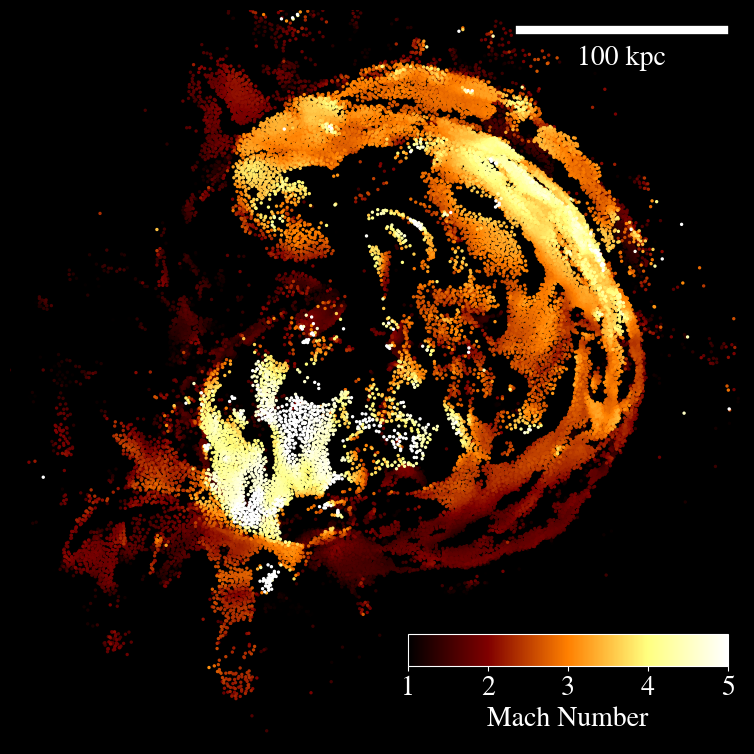}
    \caption{Snapshot of ORC model by \citet{Ivleva_2026}, which resolves a merger event inside a galaxy group environment that triggers coherent shock structures in the surrounding CGM. The colour is representing the local Mach number of the shock, while the scale in the upper right corner displays a physical size of 100\,kpc.}
    \label{fig:mergersim_mach}
\end{figure}

\subsubsection{Merger scenario}
\label{sec:merger}
Merger-driven shocks were established early on in numerical studies as a significant heating source for the CGM of a galaxy \citep{Cox:2006,Sinha:2009,Hani:2018}. Now it is starting to become apparent, that the associated shock structures can even reach far beyond the virial radius of the underlying halo under certain circumstances \citep{Bennett:2020}. First established inside galaxy clusters, such so-called merger-accelerated accretion shocks \citep{Zhang:2020} are now found also in simulated galaxy halo environments to be able to establish coherent large-scale shock structures. The mechanism is triggered by a coalescence event, where the internal (merger) shock is running into accretion shocks, which are naturally present throughout the medium.

Since most ORCs are distinguished by their extremely large physical size with respect to the host halo, it is hence now being discussed whether such merger shocks could be responsible, since the observed radio emission is suggesting a shock origin as well. Indeed, it was shown in cosmological zoom-in simulations \citep{Dolag_2023,Ivleva_2026}, that such shock structures closely match the properties of observed ORCs in morphology, size and spectral shape, although the expected surface brightness is significantly lower than for observed counterparts. \citet{Ivleva_2026} argue that this could be a consequence of missing fossil cosmic-ray populations in their model, since they have exclusively focussed on shock-accelerated electrons directly from the thermal pool. Particular in galaxy (group) environments, it is expected that the state of the hot surrounding gas phase is influenced by AGN outflows, but the extent of the provided energy budget and the relevant acceleration efficiencies for fossil cosmic-ray electrons is still widely unconstrained.

Since it forecasts a rapidly expanding shock wave, the merger model inherently predicts a variety of ORC sizes which depend on the time after coalescence. As such, the `small-sized' ORCs would be representative of the early phase after the merger event in the model, as demonstrated by Fig.~\ref{fig:mergersim_mach}. It displays the distribution of shock regions inside the CGM of the simulated halo by \citet{Ivleva_2026}, where the colour is indicating the local Mach number and can be thus interpreted as a tracer for subsequent diffuse radio emission. The expected spectrum is quite flat around $\alpha\sim-1$ to $-0.8$, and hence would imply a very high Mach number $\mathcal{M}$ inferred at early times, although it was shown that synchrotron-based measurements tend to overestimate it \citep{Whittingham:2026}. The effective Mach number in the merger model is estimated to be $\mathcal{M}\approx3$.

Although in line with their prediction for the spectral index and size with our observed ORC-candidate, \citet{Ivleva_2026} predict a high degree of polarisation at the shock structure of about $40\%$. Taking into account the significant uncertainty associated to polarisation estimates, this agrees with the only two observed ORCs that have polarisation measurements \citep[$\sim30\%$, c.f.][]{Norris_2022,Taziaux_2025_orc}. Our observed ORC-candidate, on the other hand, does not display significant polarisation, while also being significantly smaller than these two observed cases. The strong predicted polarisation from the simulation is primarily driven by the coherent magnetic field building at the shock edge, a feature which is also observed by the aforementioned polarisation measurements of the two base-line ORCs. The presence of fossil cosmic-ray electrons could reduce the observed polarisation by extending the synchrotron-emitting region into areas with less coherent magnetic-field orientations, leading to partial cancellation of the polarised emission along the line of sight. However, it is unlikely that this effect alone would completely suppress the polarisation in the merger model.

\subsubsection{AGN scenarios}
\label{sec:agn}

A number of models involving AGN-like activity in the host galaxy being responsible for ORCs formation have been proposed. Some of them involve relativistic jets \citep[][]{2023ApJ...948...25N,Lin_2024} or galactic winds \citep[][]{Fujita_2024,2026ApJ..1003...24C}, as drivers of a circular shock or injectors of relativistic particles.  
One of these models considers AGN lobes inflated by precessing jets and observed along the precession axis \citep[e.g.][]{2023ApJ...948...25N}. It requires relatively high degree of alignment of the precession axis with the line of sight, given the axisymmetric appearance of the extended radio emission. 

Two flavours of this model assume emission dominated by particles which passed the termination shock and fill the cocoon or the spine of a precessing jet instead (roughly corresponding to FR~I vs FR~II dichotomy). These scenarios in principle predict different spectral (and polarimetric) morphologies, depending on the exact configurations and effective age of the system \citep{2023ApJ...948...25N}. In general, the lobes scenario would predict a relatively flat radial profile of the spectral index and low polarisation, as a result of likely more turbulent magnetic fields in the the jets cocoon (although formation of elongated magnetically-dominated filaments might lead to the ordered magnetic fields and high degree of polarisation in some cases). In contrast, if emission from the jet's spine dominates, one might expect a higher degree of polarisation and some amount of apparent spectral gradients, reflecting the existence of the preferred direction and variations in injection spectrum along the jet's spine. 

Alternatively, a model of proton-dominated jets observed end-on is also capable of explaining salient features of ORCs invoking hadronic interactions of the jets material and the ambient medium \citep{2024ApJ...974..269L}. This model would require the host galaxy being a BCG of a moderate-size group, which can be tested by dedicated X-ray observations in the future. No X-ray counterpart is detected in the eRASS3 survey \citep{2024A&A...682A..34M,2026arXiv260727772R}. The corresponding upper limit in the 0.2–2.3\,keV band (observer frame) is approximately $F_{0.2-2.3}=2.5\times10^{-14}$\,erg\,s$^{-1}$\,cm$^{-2}$, corresponding to an X-ray luminosity upper limit of $L_{\rm X}\simeq1\times10^{44}$\,erg\,s$^{-1}$.
\begin{figure}
    \centering
    \includegraphics[width=\linewidth]{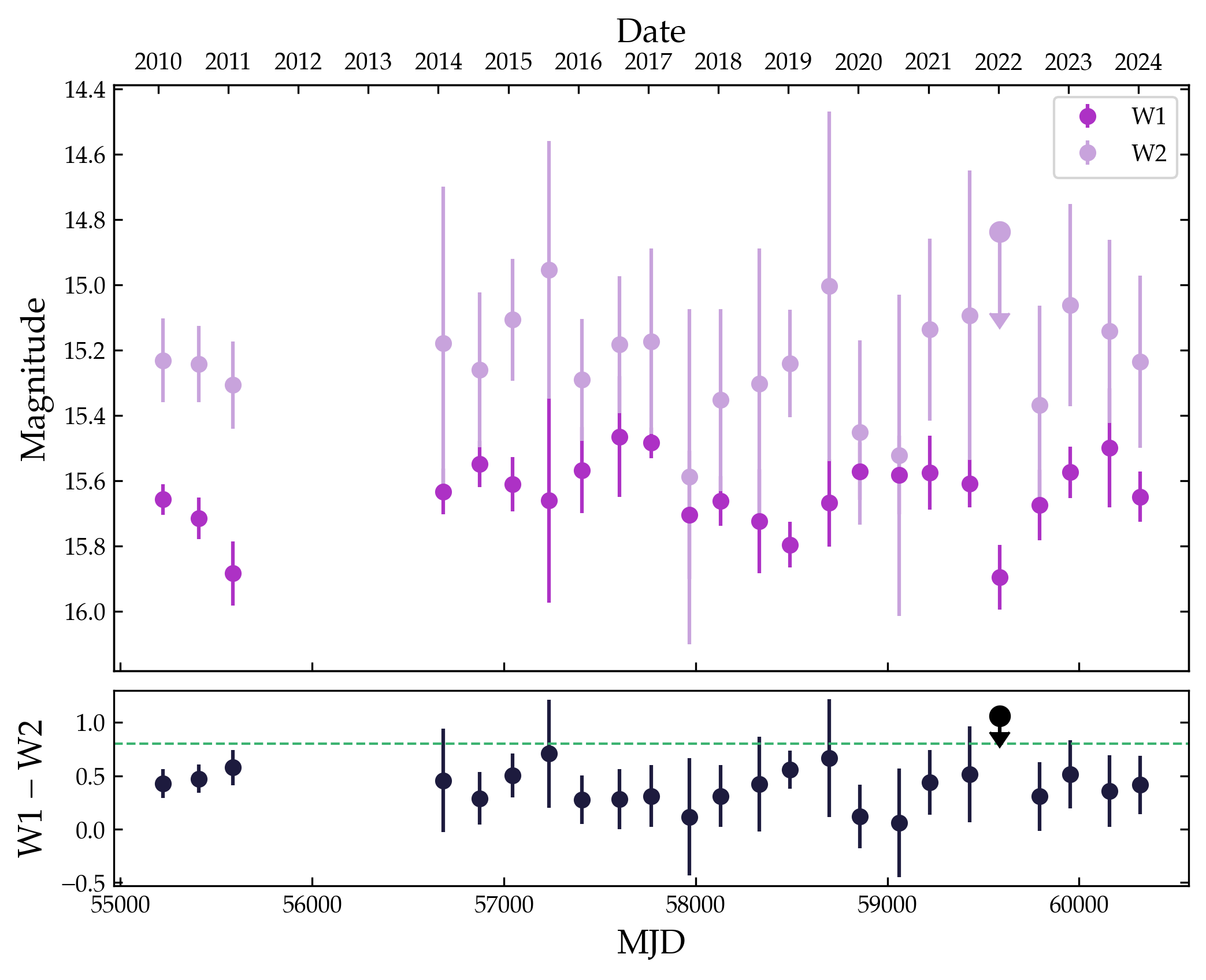}
    \caption{Long-term infrared light curves of the host galaxy WISEA\,J040016.89--432237.1 obtained from the WISE $W1$ and $W2$ bands. The $W1-W2$ colour is used to trace the contribution of heated dust in case of thermal-origin, with $W1-W2 > 0.8$ commonly adopted as a criterion for AGN-dominated infrared emission, shown as dotted green line.}
    \label{fig:wise_variability}
\end{figure}
\subsubsection{Variability in ORC\,J0400--4322}
\label{sec:variability}
We used mid-infrared photometry of ORC\,J0400--4322 from archival observations of the Wide-Field Survey Explorer \citep[WISE,][]{Wright_2010}, a space telescope, which continuously monitored the sky at $3.4\,\mathrm{\upmu m}$ ($W1$), within the NEOWISE project \citep{2011ApJ...731...53M}, at $4.6\,\mathrm{\upmu m}$ ($W2$).
NEOWISE observed any point in the sky in every six months with ten exposures per visit. We obtained the multi-band infrared light curves using the \textsc{timewise} tool \citep{neckerJannisNeTimewiseV02024, 2025A&A...695A.228N} and stacked the ten observations per visit in order to improve the SNR. The resulting light curve is shown in Fig.~\ref{fig:wise_variability}. We estimated the fractional variability in order to quantify the intrinsic variability of the light curve in both bands \citep{Schleicher_2019}. We find fractional variability amplitudes of $F_{\rm var, W1}=0.09 \pm 0.03$ and $F_{\rm var, W2}=0.16 \pm 0.09$ in the $W1$ and $W2$ bands, corresponding to variability detections at the $3.0\sigma$ and $1.8\sigma$ levels, respectively. The confirmed mid-infrared variability in the less noisy $W1$ light curve implies the presence of an active galaxy responsible for the photometric variability. The $W1-W2$ mid-infrared colour is below the widely used AGN selection cut of $m_\mathrm{W1} - m_\mathrm{W2} \geq 0.8$ \citep{2012ApJ...753...30S} or reaches it within the uncertainties in some epochs. 
Based on the empirical relation between the reliability of WISE AGN selection and the $W1-W2$ colour presented by \citet[][Fig.~6]{2012ApJ...753...30S}, the $W1-W2$ colour of ORC\,J0400--4322 corresponds to a selection reliability of approximately $50\,\%$.

We retrieved optical photometric data of ORC\,J0400--4322 from the Asteroid Terrestrial-impact Last Alert System \citep[ATLAS][]{atlas1} forced photometry server \footnote{\url{https://fallingstar-data.com/forcedphot/}} \citep{atlas2}. The multi-band light curve containing data of ATLAS-o and ATLAS-c filters spans almost $9$\,years, from August $2017$ to July $2026$. We followed the data quality cut recommendations outlined in the corresponding document of the photometry server. The resulting differential light curve is shown in Figure \ref{fig:lightcurve}. We computed the fractional variability of the ATLAS light curves in both filters, which revealed no significant variability.

Apart from scenarios involving AGN activity, tidal disruption events \citep[TDE,][]{Rees_1988} may also account for the observed variability detected in mid-infrared. \citet{Omar_2022} further proposed a causal connection between TDEs and the formation of ORCs. 
Importantly, this scenario would be consistent with a transient occurring in a quiescent galaxy. However, no clear signatures of reprocessed infrared emission by dust around the SMBH \citep[i.e. a dust echo: ][]{Sjoert_2021} are observed in the infrared light curve, which is instead dominated by stochastic variability. Furthermore, no variability was detected in optical while the vast majority of TDEs have been discovered at these energies. For ORC\,J0400--4322, however, the energy required to produce the extended radio emission is of order $10^{58}$\,erg (from the equipartition estimate\footnote{Estimated from $B_{\rm eq}=1.98\,\upmu$G, with an energy density $u\simeq2B_{\rm eq}^2/8\pi$, and a volume of $\sim10^{71}$\,cm$^3$ ($R\sim115$\,kpc).} in Sect.~\ref{sec:bfield}), several orders of magnitude above the energy typically released in a TDE ($\lesssim10^{52}$--$10^{53}$\,erg), so a single TDE is unlikely to power the ring.
Altogether, these findings suggest that ORC\,J0400--4322 may represent a case of an episodic AGN activity, similar to that observed in double-double radio galaxies \citep{double_radio}, explaining both the radio ring morphology possibly arising from past AGN activity and the current mid-infrared activity.

\section{Conclusion}
\label{conclusion}
We present the new discovery of the most distant ORC, which we name ORC\,J0400--4322, identified serendipitously in MeerKAT L-band observations. Our main findings are as follows:

\begin{enumerate}

\item The source satisfies all the defining criteria of an ORC, such as an edge-brightened, ring-like radio morphology with no counterpart at other wavelengths, centred on a massive elliptical host galaxy. With a physical diameter of $\sim 230$\,kpc, ORC\,J0400--4322 is smaller than most known ORCs. The host galaxy, WISEA\,J040016.89--432237.1, lies at $z_{\rm phot}=0.838\pm0.027$, making it the most distant confirmed ORC host so far. 

\item The integrated flux density at 1.28\,GHz for the host galaxy is 0.67\,mJy and 2.55\,mJy for the total source. The inferred radio power of $P_{\rm 1.4GHz}=2.36\times10^{24}\,$W\,Hz$^{-1}$ is relatively high compared to the currently known ORC population. The integrated radio spectral index of the full ORC ($\alpha=-1.06\pm0.03$) is steep and consistent with an aged synchrotron electron population, while the host galaxy itself shows a flatter spectrum ($\alpha=-0.67\pm0.06$). The resolved spectral index map shows no significant substructure across the ring. Under standard equipartition assumptions, we derive a magnetic field strength of $B_{\rm eq} = 1.98\,\upmu$G, lower than the equivalent CMB field at this redshift, implying that inverse Compton losses dominate over synchrotron cooling for the relativistic electron population. No conclusive polarisation is detected within the ORC. 

\item Comparison with EMU pilot data shows that ORC\,J0400--4322 would not have been classified as an ORC without the higher resolution and sensitivity of MeerKAT, revealing a bias in current catalogues towards larger, brighter objects and suggesting that smaller and distant ORCs remain undetected in existing surveys.

\item Three different formation scenarios for ORC\,J0400--4322 have been discussed. Among the scenarios considered, the AGN-driven picture, whether via precessing jet lobes/spines or proton-dominated end-on jets, appears the most probable explanation for ORC\,J0400--4322. This interpretation is supported by the detected mid-infrared variability of the host galaxy in the WISE W1 band, which points to ongoing nuclear activity, while the explosive-outflow model of \citet{Fujita_2024} and merger-shock scenarios \citep{Ivleva_2026} struggle to simultaneously reproduce the source's weak polarisation. In particular, the combination of a relatively high radio power with the lack of significant polarisation is more naturally explained by an AGN-dominated origin than by the large-scale particle acceleration processes associated with accretion or merger shocks, which typically produce the more strongly polarised emission observed in radio relics and, to some extent, radio halos. 
    
\end{enumerate}


To conclude, although the AGN scenario satisfactorily explains ORC\,J0400--4322, its weaker polarisation compared to ORC\,J0102--2450 and ORC\,1 suggests that these objects may not share a single formation mechanism. This raises the question of whether ORCs form a single homogeneous class or a `mixed bag of objects’, in which some sources arise from past AGN activity and others require additional mechanisms such as shocks. A larger sample with spectropolarimetric data will be needed to test whether any such division correlates with size, redshift or other properties.

\bibliographystyle{aa} 
\bibliography{literatur} 

\begin{acknowledgements}
ST, PMV, ELMB, AF, CJR, and DJB acknowledge the support from the DFG via the Collaborative Research Center SFB1491 \textit{Cosmic Interacting Matters - From Source to Signal}. 
AI acknowledges support by the COMPLEX project from the European Research Council (ERC) under the European Union’s Horizon 2020 research and innovation program grant agreement ERC-2019-AdG 882679. IK was supported by the Simons Foundation via the Simons Investigator Award to A. A. Schekochihin.
The MeerKAT telescope is operated by the South African Radio Astronomy Observatory, which is a facility of the National Research Foundation, an agency of the Department of Science and Innovation.
This scientific work uses data obtained from Inyarrimanha Ilgari Bundara, the CSIRO Murchison Radio-astronomy Observatory. We acknowledge the Wajarri Yamaji People as the Traditional Owners and native title holders of the Observatory site. CSIRO’s ASKAP radio telescope is part of the Australia Telescope National Facility (https://ror.org/05qajvd42). Operation of ASKAP is funded by the Australian Government with support from the National Collaborative Research Infrastructure Strategy. ASKAP uses the resources of the Pawsey Supercomputing Research Centre. Establishment of ASKAP, Inyarrimanha Ilgari Bundara, the CSIRO Murchison Radio-astronomy Observatory and the Pawsey Supercomputing Research Centre are initiatives of the Australian Government, with support from the Government of Western Australia and the Science and Industry Endowment Fund.
This paper includes archived data obtained through the CSIRO ASKAP Science Data Archive, CASDA (http://data.csiro.au).
We acknowledge data storage and computational facilities by the University of Bielefeld which are hosted by the Forschungszentrum Jülich and that were funded by German Federal Ministry of Education and Research (BMBF) projects D-LOFAR IV (05A17PBA) and D-MeerKAT-II (05A20PBA), as well as technical and operational support by BMBF projects D-LOFAR 2.0 (05A20PB1) and D-LOFAR-ERIC (05A23PB1), and German Research Foundation (DFG) project PUNCH4NFDI (460248186). 
The Legacy Surveys imaging of the DESI footprint is supported by the Director, Office of Science, Office of High Energy Physics of the U.S. Department of Energy under Contract No. DE-AC02-05CH1123, by the National Energy Research Scientific Computing Center, a DOE Office of Science User Facility under the same contract; and by the U.S. National Science Foundation, Division of Astronomical Sciences under Contract No. AST-0950945 to NOAO.
This work has made use of data from the Asteroid Terrestrial-impact Last Alert System (ATLAS) project. The Asteroid Terrestrial-impact Last Alert System (ATLAS) project is primarily funded to search for near earth asteroids through NASA grants NN12AR55G, 80NSSC18K0284, and 80NSSC18K1575; byproducts of the NEO search include images and catalogs from the survey area. This work was partially funded by Kepler/K2 grant J1944/80NSSC19K0112 and HST GO-15889, and STFC grants ST/T000198/1 and ST/S006109/1. The ATLAS science products have been made possible through the contributions of the University of Hawaii Institute for Astronomy, the Queen’s University Belfast, the Space Telescope Science Institute, the South African Astronomical Observatory, and The Millennium Institute of Astrophysics (MAS), Chile.
\end{acknowledgements}

\begin{appendix}
\label{app:optical_radio}
\onecolumn
\section{Visualisation of ORC\,J0400--4322}
\begin{figure*}[h]
    \centering
    \includegraphics[width=0.85\linewidth]{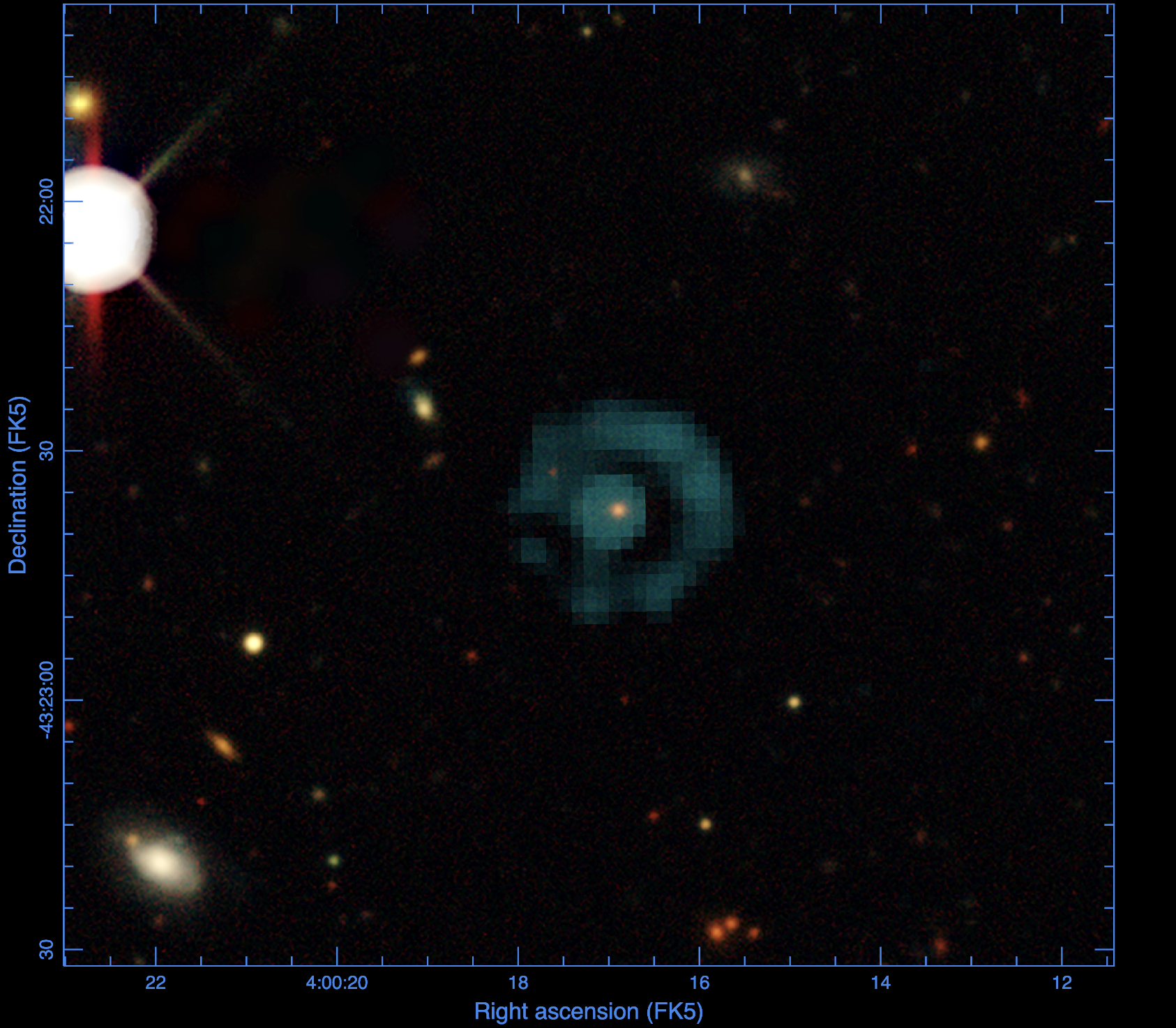}
    \caption{Visualisation of ORC\,J0400--4322 with a colour-composite image from the Legacy Survey as background overlaid with MeerKAT total intensity in cyan using CARTA.}
    \label{fig:optical_radio}
\end{figure*}

To provide a better view of ORC\,J0400--4322, Fig.~\ref{fig:optical_radio} shows a colour-composite image from the Legacy Survey DR10 with MeerKAT 1.28\,GHz total intensity contours overlaid in cyan, produced using CARTA \citep{carta}.

\section{Polarisation in ORC\,J0400--4322}
\label{app:polarisation}
\subsection{Data reduction}
\label{app:polarisation_data}
For polarisation imaging, we individually imaged the Stokes $Q$ and $U$ parameters with a channel width of 13.5\,MHz to reduce bandwidth depolarisation effects, using Briggs weighting with robust = $0$. A higher robust weighting was chosen for Stokes $Q$ and $U$ than for Stokes $I$ to increase sensitivity to diffuse polarised emission.
To optimise per-channel deconvolution of Stokes $Q$ and $U$, we used the \texttt{-squared-channel-joining} and \texttt{-join-polarizations} options in WSClean. 

As the source is located at $36\arcmin$ from the phase centre, we restricted the analysis to frequencies below 1.4\,GHz. At higher frequencies, the MeerKAT primary beam exhibits increasingly complex off-axis polarisation leakage patterns, with enhanced frequency- and parallactic-angle-dependent variations, making the instrumental polarisation leakage less stable and more difficult to calibrate \citep{HugoPerley_2024}.

\begin{figure*}
    \centering
    \includegraphics[width=\linewidth]{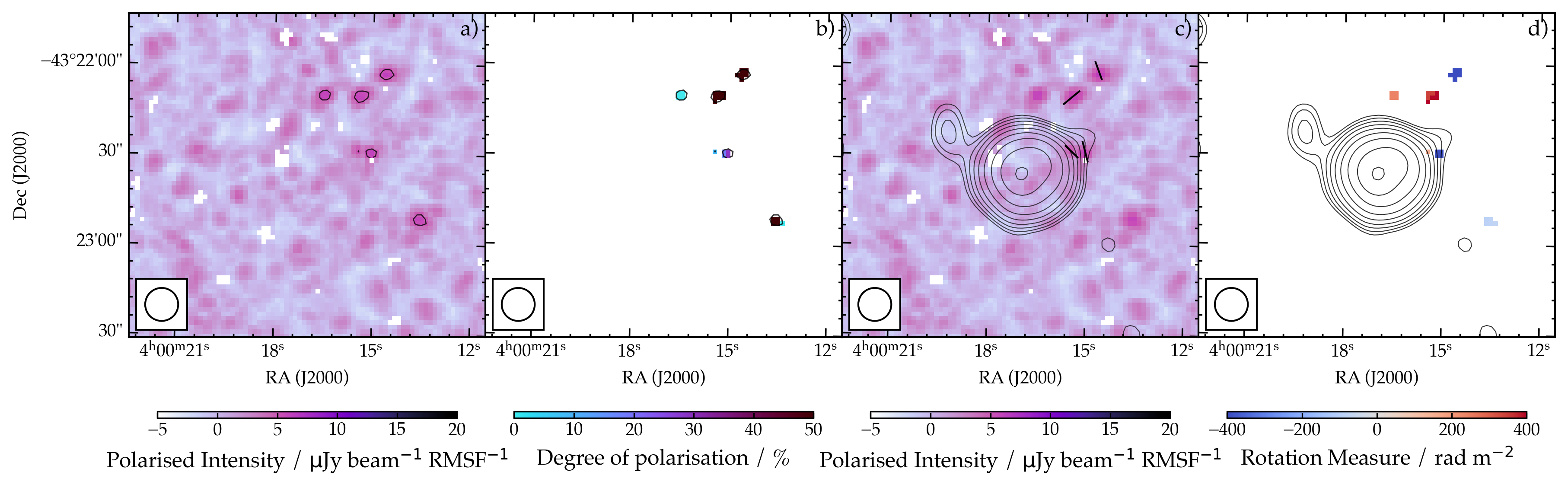}
    \caption{\textit{Panel a):} Polarised intensity of ORC\,J0400--4322 at 1131\,MHz with contours starting at $5\sigma_{\rm PI}$ and increase by $\sqrt{2}$ ($\sigma_{\rm PI}$ =$1.10\,\upmu$Jy\,beam$^{-1}$\,RMSF$^{-1}$).
    \textit{Panel b):} Fractional polarisation of ORC\,J0400--4322 at 1131\,MHz with PI contours as in panel a).
    \textit{Panel c):} Polarised intensity of ORC\,J0400--4322 with total intensity contours at 1131\,MHz starting at $3\sigma$ and increasing by a factor of $\sqrt{2}$ ($\sigma = 15\,\upmu$Jy/beam). The  Faraday rotation corrected magnetic field orientations are shown in black and scale with the polarised intensity.
    \textit{Panel d):} Foreground-corrected rotation measure of ORC\,J0400--4322 with total intensity contours as in panel c). For each panel, the circular beam of $11\arcsec$ appears in the lower left corner.}
    \label{fig_polprop}
\end{figure*}

The resulting 37 images were primary-beam corrected and convolved to a common resolution of $11\arcsec$ in order to perform RM synthesis \citep{Burn_1966,Brentjens_2005, Heald_2009_II} using RMTools\footnote{\url{https://github.com/CIRADA-Tools/RM-Tools}} \citep{rmtools, vaneck_2026}, in particular the task \texttt{rmsynth3d}. The Faraday depth range was sampled between $-699.08$ and $+699.08$ rad\,m$^{-2}$, with the Faraday depth axis oversampled by a factor of 20 relative to the RMSF FWHM, resulting in 505 Faraday depth channels.
To deconvolve the rotation measure spread function (RMSF) from the Faraday dispersion function (FDF), thereby reducing sidelobes and suppressing artefacts, we applied RM-CLEAN using the RMTools task \texttt{rmclean3d}. The RMSF has a FWHM of 55.48\,rad\,m$^{-2}$. The RM-CLEAN was performed down to a threshold of $5\sigma_{QU}$ ($\sigma_{QU} = 1\,\upmu$Jy\,beam$^{-1}$).
The noise level was estimated from emission-free regions in the Stokes $Q$ and $U$ images at selected Faraday depths, and $\sigma_{QU}$ was derived through standard error propagation. To mitigate Ricean bias, we used the \texttt{rmtools\_peakfitcube} task, which analyses the RM spectrum at each spatial pixel and fits the dominant peak in the FDF. In addition, a background polarised intensity level of $7.38\,\upmu$Jy\,beam$^{-1}$\,RMSF$^{-1}$ was estimated from Faraday depth channels free of emission and subtracted from the measured signal. The polarised intensity (PI) was computed as $\mathrm{PI} = \sqrt{Q^2 + U^2}$ \citep{Wardle_1974} and taken as the maximum value along the Faraday depth axis of the cube. The polarisation angle $\chi$ was derived from the Stokes parameters as 
$\chi = \frac{1}{2}\arctan\left(\frac{U}{Q}\right)$, 
providing the orientation of the electric field vectors projected on the sky. Assuming that the observed RM and polarised emission originate from the same region, the intrinsic polarisation angle was obtained by derotating the observed angles according to 
$\chi_0 = \chi - \mathrm{RM}\,\lambda_0^2 + \frac{\pi}{2}$,
where $\lambda_0^2$ is the weighted mean of the observed $\lambda^2$ values based on the channel weights used in RM synthesis. For these data, we find $\lambda_0^2 = 0.0702\,\mathrm{m}^2$, corresponding to 1311\,MHz, which was used as the reference wavelength. 
The RM represents the observed rotation measure after correcting for Faraday rotation from the Galactic foreground. We estimated the Galactic contribution using the most recent Galactic RM map \citep{Hutschenreuter_2022}, obtaining $\mathrm{RM}_{\mathrm{Gal}} = 2.13 \pm 1.11$\,rad\,m$^{-2}$. For the source redshift of $z_{\mathrm{phot}}=0.828$, the corresponding source-rest-frame RM would be larger by a factor of $(1+z_{\mathrm{phot}})^2 \approx 3.34$, assuming that the Faraday rotation originates at the source. We retain the observed-frame RM values throughout our analysis, as these are directly measured from the observed polarisation data.



\subsection{Polarised properties}
\label{sec:pol}
In Fig.~\ref{fig_polprop}, we present the polarised intensity, fractional polarisation, magnetic field orientations, and RM of ORC\,J0400--4322. 
As the data have not been XY-phase calibrated, the polarisation angles are arbitrary in an absolute sense.
To mitigate the bias introduced by the positive-definite noise distribution, we correct in first instance for Ricean bias as described in Sect.~\ref{app:polarisation_data} and we further subtract the mean background level (mean$_{\rm PI}=7.38\,\upmu$Jy\,beam$^{-1}$\,RMSF$^{-1}$) from the polarised intensity maps \citep{Heald_2009_II}. We then apply a clipping threshold of $5\,\sigma_{\rm PI}$ to ensure that only significant polarised emission is considered. The noise levels in polarised intensity, $\sigma_{\rm PI}$, are estimated from source-free regions of the bias-corrected maps. As the effective frequency\footnote{In this case, scaling to a common reference frequency is essential because only frequencies below 1.4\,GHz are included in the RM synthesis.} of the polarisation maps produced by RM synthesis is determined by the weighted mean $\lambda_0^2$, rather than the central observing frequency, the Stokes~$I$ maps were scaled to a common reference frequency of 1131\,MHz before computing the fractional polarisation.

ORC\,J0400--4322 exhibits only weakly polarised emission, with detectable signal confined to discrete patches along the ring, shown in panel a) of Fig.~\ref{fig_polprop}. In these regions, the degree of polarisation reaches approximately $10$–$20\,\%$, shown in panel b) of Fig.~\ref{fig_polprop}. We note that the polarised emission is not spatially resolved, with its extent remaining smaller than the restoring beam. Therefore, the measured fractional polarisation of $\sim10-20\,\%$ should be interpreted with caution, as beam depolarisation and unresolved substructure may affect the measured values. The weak observed polarisation may reflect a combination of an intrinsically weak ordered magnetic field component, beam depolarisation, and Faraday depolarisation. At the effective observing frequency of $1131\,\mathrm{MHz}$, the corresponding source-rest-frame frequency is approximately $2.07\,\mathrm{GHz}$ for $z_{\mathrm{phot}}=0.828$, assuming the emission originates at the source. However, given the limited angular resolution and frequency coverage, we cannot distinguish between the possible depolarisation mechanisms. 

Compared to ORC\,J0102--2450 \citep{Taziaux_2025_orc}, ORC\,J0400--4322 does not display a coherent large-scale polarisation pattern, indicating that the ordered field component, if present, is considerably weaker or more strongly depolarised. The magnetic field orientation inferred in panel c) of Fig.~\ref{fig_polprop} appears to roughly follow the curvature of the ring, in qualitative analogy to ORC\,J0102--2450 \citep{Taziaux_2025_orc}, although the structure is considerably less well defined. Given the limited angular resolution, small-scale field ordering cannot be resolved. We note that the polarisation calibration is not fully constrained, as no dedicated polarisation calibrator was available and a leakage calibrator was used instead. While this does not significantly affect the total intensity or fractional polarisation, the absolute polarisation angle, and thus the inferred magnetic field orientation, may be subject to a systematic uncertainty. 
The RM distribution shown in panel d) of Fig.~\ref{fig_polprop} ranges between approximately $-400$ and $+250~\mathrm{rad\,m^{-2}}$ across the ring, without evidence for a coherent large-scale gradient or substructure. This is consistent with a turbulent magneto-ionic medium and/or strong beam depolarisation.

\section{Light curves}
In this section, we present the multi-band long-term differential optical light curves of the host galaxy WISEA\,J040016.89--432237.1 obtained from the ATLAS survey, showning no significant variability.

\begin{figure*}[h]
    \centering
    \includegraphics[width=0.95\linewidth]{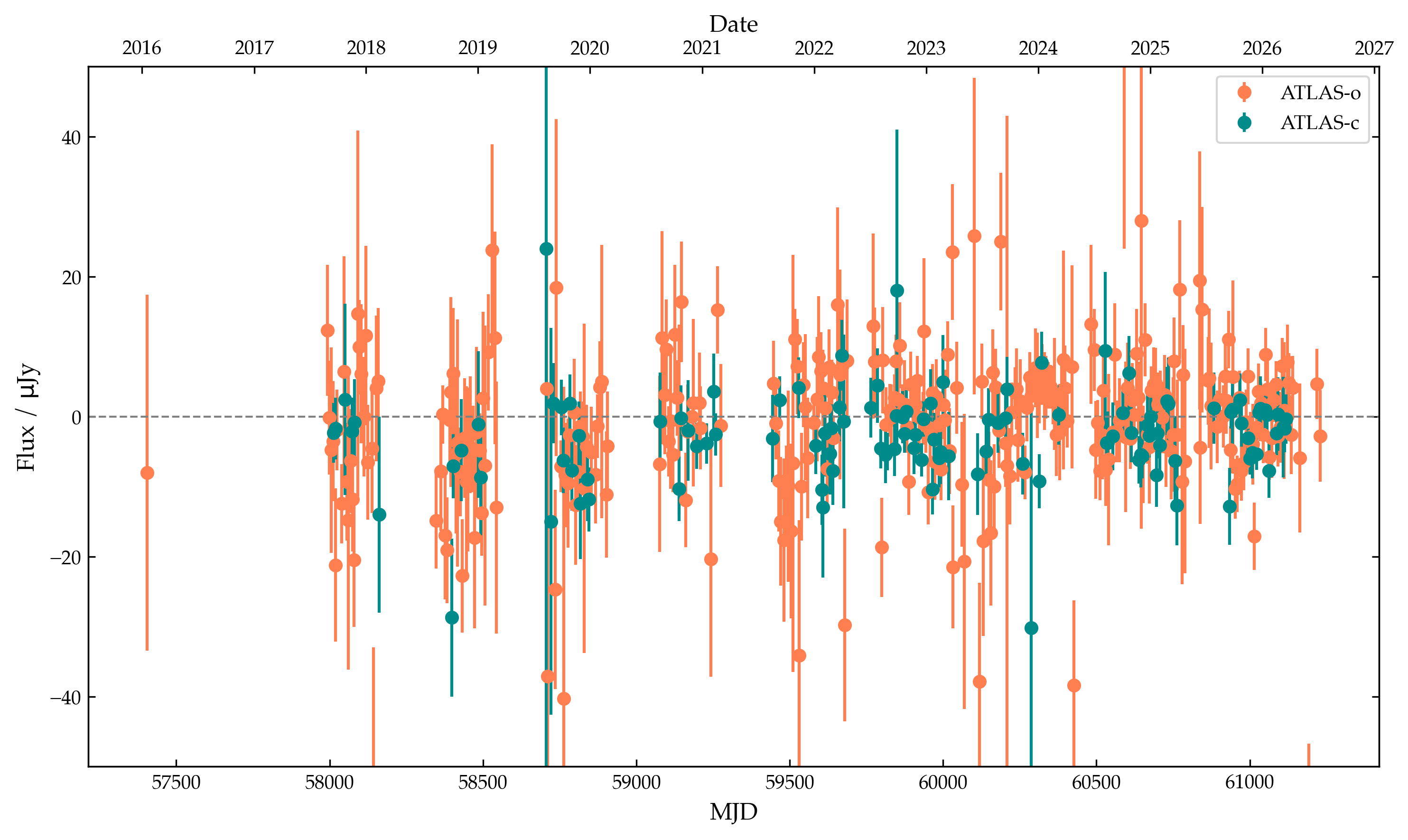}
    \caption{Long-term differential optical light curves of the host galaxy WISEA\,J040016.89--432237.1 obtained from the ATLAS survey of the orange (o) and cyan (c) filters with a seven days binning.}
    \label{fig:lightcurve}
\end{figure*}

\end{appendix}

\end{document}